\documentclass[12pt,a4paper]{article}
\usepackage{authblk}
\usepackage[utf8]{inputenc}
\usepackage{a4wide}
\usepackage{setspace}
\usepackage{amsmath}
\usepackage[T1]{fontenc}
\usepackage{graphicx}
\usepackage{cite}
\usepackage{float}
\usepackage{color}

\author{Tiago Kroetz}
\affil{Universidade Tecnol{\'o}gica Federal do Paran{\'a}, Pato Branco, Paran{\'a}, Brasil\\kroetz@utfpr.edu.br}
\title{%
Revisiting and Comparing the Carnot Cycle and the Otto Cycle\\
\bigskip
\itshape Revisitando e Comparando o Ciclo de Carnot e o Ciclo Otto\\%
}
\date{}

\begin{document}

\maketitle

\abstract{{\footnotesize The reversibility of the Carnot Cycle makes it the most efficient thermodynamic cycle to convert energy as heat into work operating between two thermal reservoirs at different temperatures. The Otto cycle represents an idealization of the processes in the spark-ignition 4-stroke internal combustion engine operation. Some aspects of these two crucial thermodynamic cycles will be presented here in a comparative manner. This highlights why the Carnot Cycle does not offer advantages over the Otto Cycle in the operation of real thermal engines when we consider the efficiency and work done per cycle dependent on the compression ratio of the cycles.}}
\begin{flushleft}
\end{flushleft}
\begin{center}
\bf{Resumo}
\end{center}
{\footnotesize A reversibilidade do Ciclo de Carnot faz dele o ciclo termodinâmico de máxima eficiência na trasformação de calor em trabalho a partir de dois reservatórios térmicos a temperaturas distintas. O ciclo Otto representa uma idealização dos processos que ocorrem no funcionamento dos motores de combustão interna de 4 tempos por ignição elétrica. Serão apresentados aqui alguns aspectos dessses dois importantes ciclos termodinâmicos de maneira comparativa. Com isso, evidencia-se os motivos pelos quais o Ciclo de Carnot não apresenta vantagens em relação ao Ciclo Otto quando considera-se a dependência da eficiência e do trabalho líquido por ciclo com a taxa de compressão dos ciclos.
}
\begin{flushleft}
{\footnotesize\textbf{Palavras-chave}: taxa de compressão, eficiência, ciclos termodinâmicos}
\end{flushleft}

\section{Introduction}
\label{intro}

According to the Carnot theorem, any engine operating between two thermal reservoirs is less efficient than a thermodynamic cycle operating reversibly between the same reservoirs \cite{Carnot}. After being introduced to the Carnot theorem and the Carnot cycle, students often raise the question about the feasibility of a real Carnot engine for power generation. The standard answer blames the technical impediments in implementing the Carnot cycle (e.g., zero friction, perfect thermal conductivity, heat transfer through a zero temperature difference, and close to zero power due to the shortness of adiabatic transformations succeeding slow isothermal transformations). However, beyond the efficiencies with the same thermal reservoirs, further comparisons between properties of the Carnot cycle and other cycles are rarely made to answer that question.

Thermodynamic cycle efficiencies considering different shapes in $p$ vs. $V$ diagram have been discussed considering different aspects until recent years. Most of them addressed the topic of locating the states where the heat changes the sign, considering triangle cycles \cite{Dickerson}, elliptical cycles \cite{Velasco}, linear-parabolic cycles \cite{Arenzon}, Sadly Cannot cycles \cite{Reed}, unconventional lobe \cite{Chen} and even a general formalism to treat arbitrary shapes (including star-shaped and heart-shaped cycles) \cite{Konye}. Other aspects beyond the efficiency are also compared for the Carnot cycle with possible modifications on it \cite{Kaufman}.

In this work, we intend to complement the answer about the feasibility of a real Carnot engine beyond the mentioned technical impediments. The complement is given by comparing the Carnot cycle with a thermodynamic cycle which idealizes the processes in a spark-ignition 4-stroke internal combustion engine - the Otto cycle \cite{Heywood}. We revisit some general aspects and obtain expressions for the efficiency and work per cycle considering the Carnot cycle in Sec. \ref{secCarnot} and the Otto cycle in Sec. \ref{secOtto}. We compare the cycles constraining three common features between them: the compression ratio in Sec. \ref{secr}, the efficiency in Sec. \ref{sece} and the thermal reservoirs in Sec. \ref{secT}. A concluding discussion of the findings is offered in Sec. \ref{conc}.

\section{The Carnot Cycle}
\label{secCarnot}
\begin{figure}[H]
\begin{center}
\includegraphics[width=0.7\textwidth]{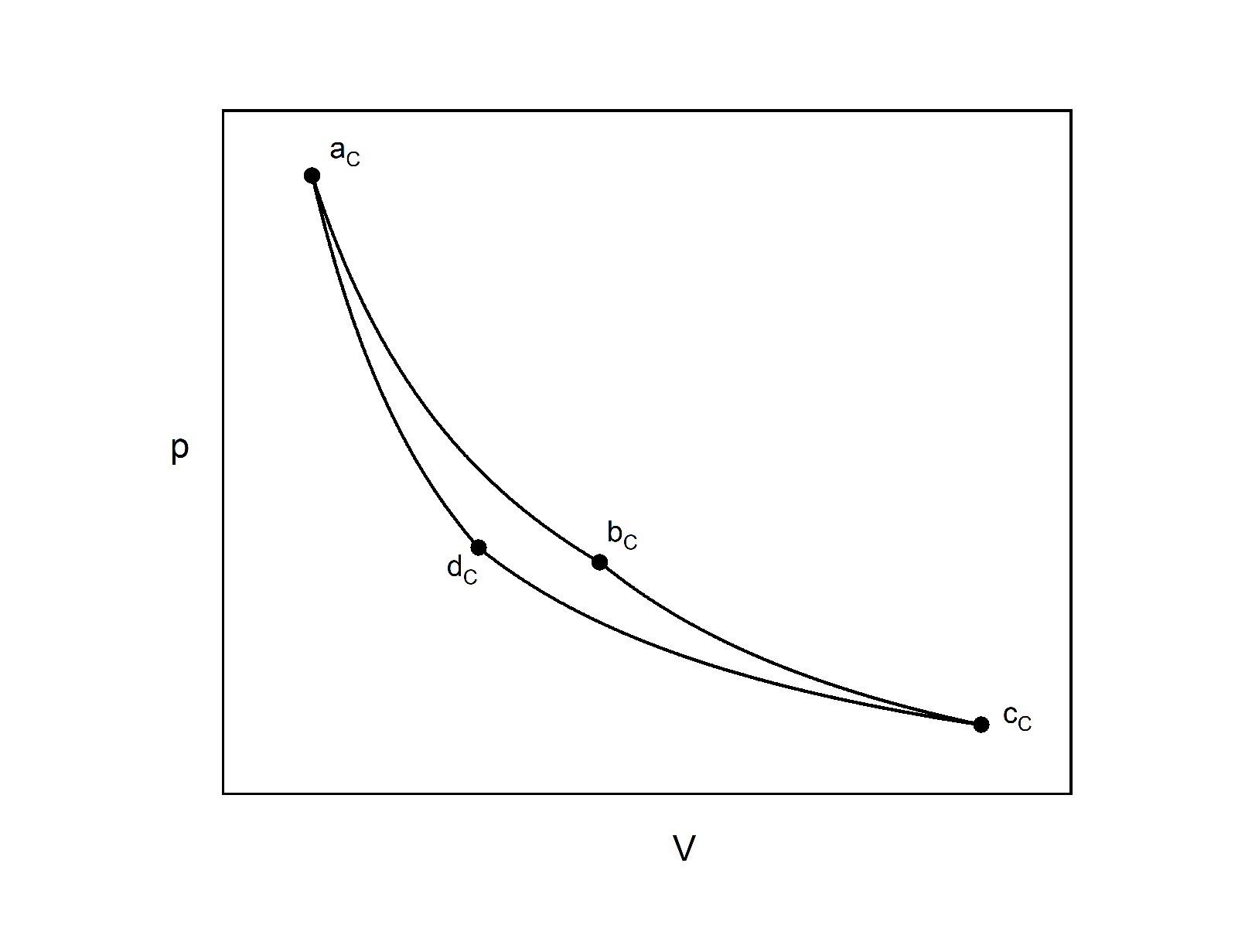}
\caption{Schematic view of a Carnot Cycle. The processes $a_C \rightarrow b_C$ and $c_C \rightarrow d_C$ are isothermal transformations. The processes $b_C \rightarrow c_C$ and $d_C \rightarrow a_C$ are adiabatic transformations.}
\label{Carnot}
\end{center}
\end{figure}

The Carnot cycle is defined by the four processes depicted in the $p$ vs. $V$ diagram of Fig. \ref{Carnot}.
The transformation $a_C \rightarrow b_C$ is performed at thermodynamic equilibrium with a hot thermal reservoir, and $c_C \rightarrow d_C$ is performed at thermodynamic equilibrium with a cold thermal reservoir. This feature allows us to identify $a_C \rightarrow b_C$ as an isothermal expansion and $a_C \rightarrow b_C$ as an isothermal contraction. According to the First Law of Thermodynamics, as the internal energy of the gas remains unchanged during isothermal processes, the heat absorbed by the gas during $a_C \rightarrow b_C$ is integrally used to expand it. Likewise, the heat transferred from the gas to the cold reservoir during $c_C \rightarrow d_C$ comes integrally from the work done by the surroundings on the gas to contract it.

The transformations $b_C \rightarrow c_C$ and $d_C \rightarrow a_C$ occur without any contact with the thermal reservoirs and could be motivated by the inertial movement of a piston after each isothermal transformation. This feature allows us to identify $b_C \rightarrow c_C$ as an adiabatic expansion and $d_C \rightarrow a_C$ as an adiabatic contraction (without heat exchange between the system and the surroundings). According to the First Law of Thermodynamics, as there is no heat exchanged, the temperature of the gas decreases until the temperature of the cold thermal reservoir along $b_C \rightarrow c_C$. Also, it rises until the temperature of the hot thermal reservoir along $d_C \rightarrow a_C$.

The processes $a_C \rightarrow b_C$ and $c_C \rightarrow d_C$ are reversible since they are performed at equilibrium conditions between the gas and its surroundings. The processes $b_C \rightarrow c_C$ and $d_C \rightarrow a_C$ are also reversible since the entropy of the gas remains unchanged as no heat is transferred from it to the surroundings. Therefore, the whole cycle is considered reversible, meaning the universe's entropy remains unchanged after the gas completes the cycle \cite{Marcella, clausius}. As a consequence of the Second Law of Thermodynamics, it is possible to conclude that a reversible heat engine is the most efficient one operating between two given thermal reservoirs. Remarkably, Carnot concluded that before either the First Law or the Second Law of Thermodynamics had been established \cite{Carnot}. Thus, the Carnot efficiency will always be greater when compared with any other thermodynamic cycle with maximum and minimum temperatures equal to that of the hot and cold thermal reservoirs used in a Carnot Cycle.

The maintenance of temperature of $a_C \rightarrow b_C$ and $c_C \rightarrow d_C$ associated with the ideal gas state equation leads to the following relations
\begin{equation}
    p_{b_C}V_{b_C}=p_{a_C}V_{a_C},
    \label{Carab}
\end{equation}
\begin{equation}
    p_{d_C}V_{d_C}=p_{c_C}V_{c_C}.
    \label{Carcd}
\end{equation}
The First Law of Thermodynamics associated with the ideal gas state equation leads to the following relations for the adiabatic transformations $b_C \rightarrow c_C$ and $d_C \rightarrow a_C$:
\begin{equation}
    p_{b_C}V_{b_C}^\gamma=p_{c_C}V_{c_C}^\gamma,
    \label{Carbc}
\end{equation}
\begin{equation}
    T_{b_C}V_{b_C}^{\gamma-1}=T_{c_C}V_{c_C}^{\gamma-1},
    \label{CarbcT}
\end{equation}
\begin{equation}
     p_{d_C}V_{d_C}^\gamma=p_{a_C}V_{a_C}^\gamma,
     \label{Carda}
\end{equation}
\begin{equation}
     T_{d_C}V_{d_C}^{\gamma-1}=T_{a_C}V_{a_C}^{\gamma-1}.
     \label{CardaT}
\end{equation}
where $T$ is the temperature $\gamma$ is the adiabatic index defined by the heat capacity ratio $\gamma=c_p/c_V$. Here $c_p$ is the heat capacity at constant pressure, and $c_V$ is the heat capacity at constant volume. For an ideal gas $c_p=c_V+R$ (where $R=8.314 J.mol^{-1}.K^{-1}$ is the ideal gas constant) and $c_V=fR/2$, where $f$ is the number of degrees of freedom (3 for a monatomic ideal gas, 5 for a diatomic ideal gas or a gas of linear molecules and 6 for a polyatomic ideal gas \cite{Zemansky, Kroetz}).

By dividing equation (\ref{Carbc}) by (\ref{Carab}), it is possible to find an expression for the volume of the state $b_C$
\begin{equation}
    V_{b_C}^{\gamma-1}=\frac{p_{c_C}V_{c_C}^\gamma}{p_{a_C}V_{a_C}}.
    \label{vbc}
\end{equation}
Similarly, by dividing equation (\ref{Carda}) by (\ref{Carcd}), it is possible to find an expression for the volume of the state $d_C$
\begin{equation}
    V_{d_C}^{\gamma-1}=\frac{p_{a_C}V_{a_C}^\gamma}{p_{c_C}V_{c_C}}.
    \label{vdc}
\end{equation}
We can relate the ratios $V_{b_C}/V_{a_C}$ and $V_{c_C}/V_{d_C}$ dividing equation (\ref{CarbcT}) by (\ref{CardaT}) and recognizing that $T_{b_C}=T_{a_C}=T_h$ and $T_{d_C}=T_{c_C}=T_c$, where $T_h$ is the hot reservoir temperature and $T_c$ is the cold reservoir temperature. Thus, we can write
\begin{equation}
    \frac{V_{b_C}}{V_{a_C}}=\frac{V_{c_C}}{V_{d_C}}.
    \label{rVolC}
\end{equation}
It is useful to define the compression ratio of the cycle as the ratio of the largest to smallest volume of the gas. For the Carnot cycle, we have
\begin{equation}
    r_{V_C} \equiv \frac{V_{c_C}}{V_{a_C}}.
    \label{rVC}
\end{equation}
The relevance of this parameter is rarely discussed for the Carnot cycle, while it is emphasized in the context of many other thermodynamic cycles. The compression ratio is directly related to the piston displacement during each stroke as it is proportional to the ratio of the largest to the smallest volume of the gas in the cylinder. Therefore, the relation between the Carnot cycle properties and the compression ratio is essential to investigate the technical limitations of implementing this cycle.

We use a sign convection for heat where $Q>0$ if the heat is absorbed by the working gas from the hot reservoir and $Q<0$ if the heat is rejected from the working gas to the cold reservoir. The heat is transferred from the hot reservoir to the working gas during the isothermal expansion $a_C \rightarrow b_C$, which leads to
\begin{equation}
    Q_{in_C}= Q_{a_Cb_C} =p_{a_C}V_{a_C}\ln\left({\frac{V_{b_C}}{V_{a_C}}}\right).
    \label{QinC}
\end{equation}
Similarly, the heat is rejected from the working gas to the cold reservoir during the isothermal process $c_C \rightarrow d_C$, which leads to
\begin{equation}
    Q_{out_C}=\mid Q_{c_Cd_C} \mid=p_{c_C}V_{c_C}\ln\left({\frac{V_{c_C}}{V_{d_C}}}\right).
    \label{QoutC}
\end{equation}
 The efficiency of a thermodynamic cycle can be defined as $e=W/Q_{in}$, where $W$ is the net work done by the gas per cycle, given by the First Law of Thermodynamics as the difference $W=Q_{in}-Q_{out}$. This leads to the relation
\begin{equation}
    e = 1-\frac{Q_{out}}{Q_{in}}.
    \label{efici}
\end{equation}
Substituting equations (\ref{QinC}) and (\ref{QoutC}) into equation (\ref{efici}), and using the identity expressed in equation (\ref{rVolC}) we have
\begin{equation}
    e_C = 1-\frac{p_{c_C}V_{c_C}}{p_{a_C}V_{a_C}},
    \label{eficiC}
\end{equation}
in which, by applying the ideal gas state equation in states $c_C$ and $a_C$, it is possible to express $e_C$ in terms of $T_h$ and $T_c$ as $e_C=1-T_c/T_h$ as it is better known.

The net work done per cycle is poorly investigated when introductory physics textbooks address the Carnot cycle. This quantity is proportional to the power performed by the engine and corresponds to the inner area of the cycle represented in a $p$ vs. $V$ diagram. By substituting equations (\ref{QinC}) and (\ref{QoutC}) in $W=Q_{in}-Q_{out}$, using the identity expressed in equation (\ref{rVolC}) and the equation (\ref{vbc}) for the volume $V_{b_C}$ we obtain
\begin{equation}
   W_C=\left(\frac{p_{a_C}V_{a_C}}{\gamma-1}\right)\left( 1-\frac{p_{c_C}V_{c_C}}{p_{a_C}V_{a_C}} \right)\ln\left({\frac{p_{c_C}V_{c_C}^\gamma}{p_{a_C}V_{a_C}^\gamma}}\right).
   \label{WC1}
\end{equation}
By recognizing the expression of Carnot efficiency (\ref{eficiC}) in equation (\ref{WC1}) and by applying the definition of $r_{V_C}$ expressed in equation (\ref{rVC}) it is possible to write
\begin{equation}
   \frac{W_C}{p_{a_C}V_{a_C}}=\left(\frac{e_C}{\gamma-1}\right)\ln\left[(1-e_C)r_{V_C}^{\gamma-1}\right].
   \label{WC2}
\end{equation}
There is a non-monotonic dependence of $W_C$ on $e_C$ in the equation (\ref{WC2}), since $W_C=0$ for $e_C=0$ and $W_C=0$ for $e_C=1-r_{V_C}^{1-\gamma}$. The second case is surprisingly equal to the Otto cycle efficiency with the same compression ratio, as we will see in the next session.

\begin{figure}[H]
\begin{center}
\includegraphics[width=0.9\textwidth]{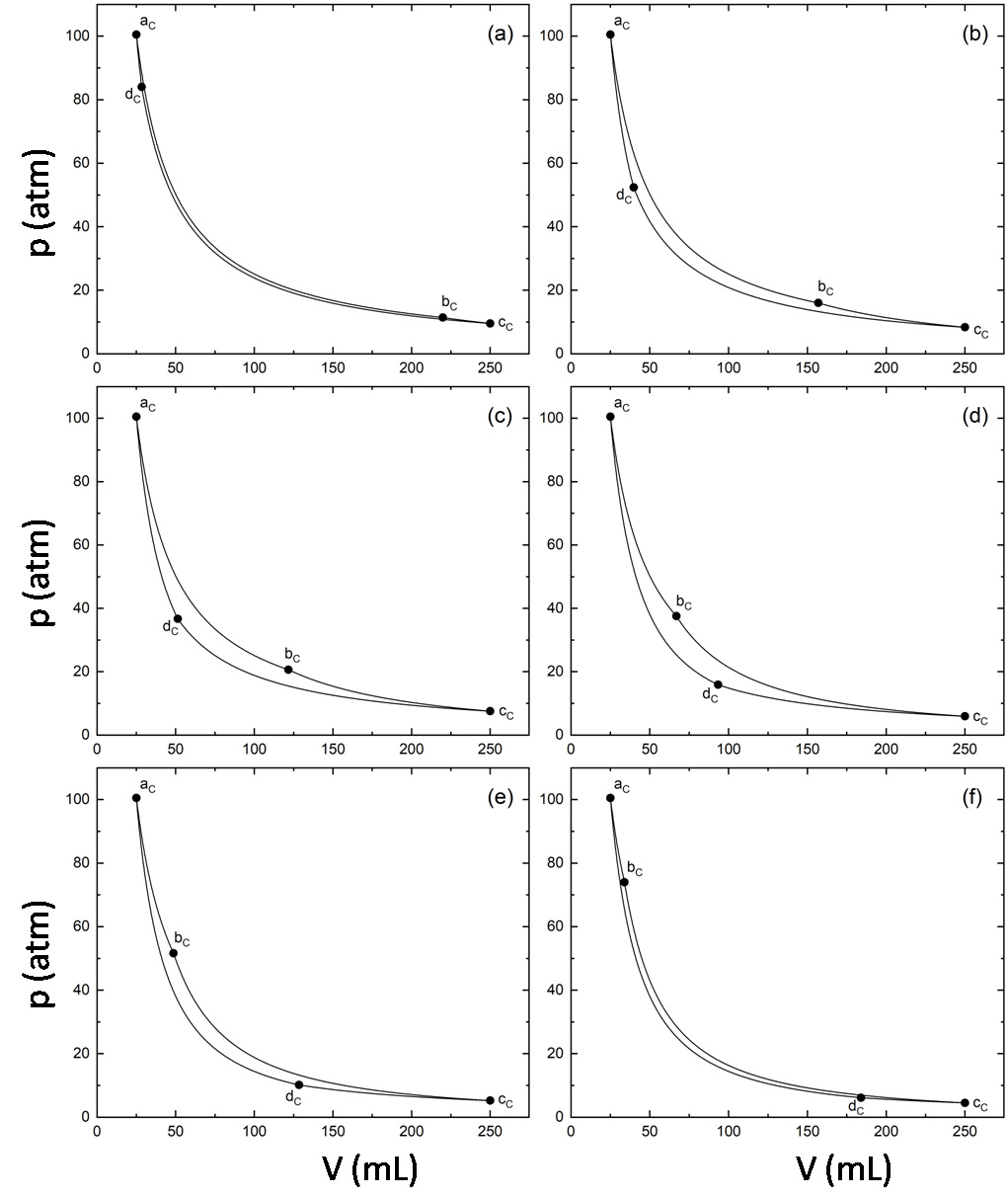}
\caption{Examples of Carnot cycles of same compression ratio $r_{V_C}=10$, working gas with $\gamma=1.4$ and different efficiencies $e_C$. The efficiencies are (a) $e_C=0.05$, (b) $e_C=0.17$, (c) $e_C=0.25$, (d) $e_C=0.41$, (e) $e_C=0.48$ and (f) $e_C=0.55$.}
\label{Carnots}
\end{center}
\end{figure}

We illustrate the non-monotonic dependence of $W_C$ on $e_C$ by representing some Carnot cycles of different efficiencies and the same compression ratio in the $p$ vs. $V$ diagrams in Fig. \ref{Carnots}. There, we fixed $r_{V_C}=10$ and $(V_{a_C},p_{a_C})=(25 mL, 75.36 atm)$ for all cycles. The $p_{c_C}$ values are determined for each $e_C$ using equation (\ref{eficiC}), while $V_{b_C}$ and $V_{d_C}$ are determined by equations (\ref{vbc}) and (\ref{vdc}), respectively. After that, the values of $p_{b_C}$ and $p_{d_C}$ are determined using equations (\ref{Carab}) and (\ref{Carcd}), respectively. As we can see, the area inside the cycles grows as the efficiency becomes greater than zero until it starts to shrink as the efficiency gets close to $e_{C_{max}}=1-r_{V_C}^{1-\gamma}\sim 0.6$. In the case of $e_C=0$, the volume expansion and contraction happen along the same isothermal process. In contrast, in the case of $e_C=e_{C_{max}}$, the volume expansion and contraction happen along the same adiabatic process.

\section{The Otto Cycle}
\begin{figure}[H]
\begin{center}
\includegraphics[width=0.7\textwidth]{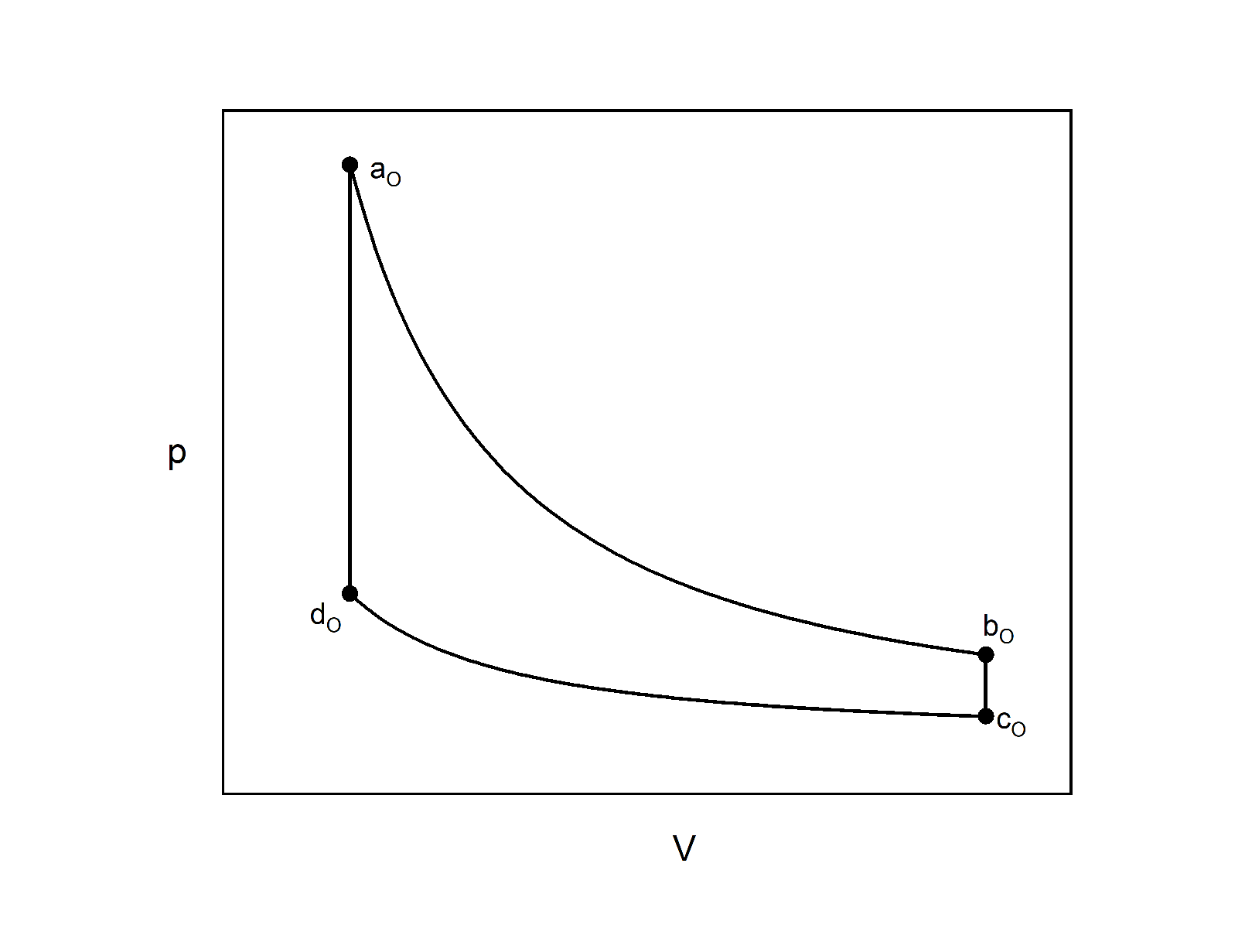}
\caption{Schematic view of an Otto Cycle. The processes $a_O \rightarrow b_O$ and $c_O \rightarrow d_O$ are adiabatic transformations. The processes $b_O \rightarrow c_O$ and $d_O \rightarrow a_O$ are isochoric transformations.}
\label{Otto}
\end{center}
\end{figure}

The Otto cycle is defined by the four processes depicted in the $p$ vs. $V$ diagram of Fig. \ref{Otto}.
\label{secOtto}
 This cycle outlines a sequence of thermodynamic processes in an idealized spark-ignition 4-stroke internal combustion engine of a piston-cylinder system. The transformations $a_O \rightarrow b_O$ and $c_O \rightarrow d_O$ are adiabatic processes and represent the rapid expansion and compression of the gas into the cylinder by the piston movement. The transformation $d_O \rightarrow a_O$ represents the explosion of the fuel-air mixture, causing a sudden pressure increase at a constant volume. The transformation $b_O \rightarrow c_O$ represents the exhaustion of the combustion products, dropping the working gas pressure instantaneously during a constant volume process. There are also two additional processes omitted in Fig. \ref{Otto}: an isobaric contraction for the exhaust of wasting combustion products and an isobaric expansion at the same pressure for the intake of the cool fuel-air mixture.

The adiabatic transformations $a_O \rightarrow b_O$ and $c_O \rightarrow d_O$ obey the relations:
\begin{equation}
    p_{b_O}V_{b_O}^\gamma=p_{a_O}V_{a_O}^\gamma,
    \label{Ottoab}
\end{equation}
\begin{equation}
    T_{b_O}V_{b_O}^{\gamma-1}=T_{a_O}V_{a_O}^{\gamma-1},
    \label{OttoabT}
\end{equation}
\begin{equation}
     p_{c_O}V_{c_O}^\gamma=p_{d_O}V_{d_O}^\gamma,
     \label{Ottocd}
\end{equation}
\begin{equation}
     T_{c_O}V_{c_O}^{\gamma-1}=T_{d_O}V_{d_O}^{\gamma-1}.
     \label{OttocdT}
\end{equation}
The compression ratio of the Otto Cycle is defined by
\begin{equation}
    r_{V_O} \equiv \frac{V_{b_O}}{V_{a_O}} \equiv \frac{V_{c_O}}{V_{d_O}},
    \label{rvo}
\end{equation}
since $V_{c_O}=V_{b_O}$ and $V_{a_O}=V_{d_O}$. It is also useful to define a pressure ratio as
\begin{equation}
    r_{p_O} \equiv \frac{p_{a_O}}{p_{d_O}},
    \label{rpo}
\end{equation}
where $p_{a_O}/p_{d_O}=p_{b_O}/p_{c_O}$ by dividing equation (\ref{Ottoab}) by (\ref{Ottocd}). The pressure ratio $r_{p_O}$ is determined by the combustion reaction of the air-fuel mixture.

The heat is transferred to the working gas during the isochoric process $d_O \rightarrow a_O$, while the heat is rejected from the working gas during the isochoric process $b_O \rightarrow c_O$. The heat exchanged at constant volume is defined as $Q_V=nc_V\Delta T$, where $n$ is the number of moles, which can be rewritten as $Q_V=(c_V/R)V\Delta p$ by applying the ideal gas state equation. As a result, it is possible to write
\begin{equation}
    Q_{in_O}= Q_{d_Oa_O} =\frac{c_V}{R}p_{a_O}V_{a_O}\left(1-\frac{1}{r_{p_O}}\right),
    \label{QinO}
\end{equation}
\begin{equation}
    Q_{out_O}=\mid Q_{b_Oc_O} \mid=\frac{c_V}{R}p_{b_O}V_{b_O}\left(1-\frac{1}{r_{p_O}}\right).
    \label{QoutO}
\end{equation}
Substituting equations (\ref{QinO}) and (\ref{QoutO}) into equation (\ref{efici}), we have
\begin{equation}
    e_O=1-\frac{p_{b_O}V_{b_O}}{p_{a_O}V_{a_O}},
    \label{eficO1}
\end{equation}
where we can use the relation between $a_O$ and $b_O$ expressed by equation (\ref{Ottoab}) and the compression ratio defined in (\ref{rvo}) and write
\begin{equation}
    e_O=1-\frac{1}{r_{V_O}^{\gamma-1}}.
    \label{eficiO}
\end{equation}
On the other hand, we can obtain the work done per Otto cycle by substituting equations (\ref{QinO}) and (\ref{QoutO}) into the relation $W=Q_{in}-Q_{out}$. This leads to
\begin{equation}
    W_O=\frac{c_V}{R}\left(1-\frac{1}{r_{p_O}}\right)p_{a_O}V_{a_O}\left(1-\frac{p_{b_O}V_{b_O}}{p_{a_O}V_{a_O}}\right).
    \label{WO1}
\end{equation}
By recognizing the expression of Otto efficiency (\ref{eficO1}) in (\ref{WO1}) and using the relation $\gamma=c_p/c_V$, where $c_p=c_V+R$, we can write
\begin{equation}
   \frac{W_O}{p_{a_O}V_{a_O}}=\left(\frac{e_O}{\gamma-1}\right)\left(1-\frac{1}{r_{p_O}}\right),
   \label{WO2}
\end{equation}
which reveals a monotonic positive dependence of $W_O$ on the parameters $r_{p_O}$ and $e_O$.

\section{Carnot Cycle vs. Otto Cycle with $r_{V_C}=r_{V_O}$}
\label{secr}

Although the Carnot cycle is the pinnacle of efficiency when compared to any other thermodynamic cycle operating within the same limits of temperatures, it may be useful to investigate how its efficiency compares with the Otto efficiency when we constrain the compression ratio as the common parameter. By making $r_{V_C}=r_{V_O}=r_V$ on equation (\ref{WC2}) and enforcing the argument inside the logarithm to be greater than one, we find the condition
\begin{equation}
    e_C<1-\frac{1}{r_V^{\gamma-1}} \implies e_C<e_O,
\end{equation}
i.e., the Carnot efficiency is always lesser than the Otto efficiency when both cycles have the same compression ratios.

\begin{figure}[H]
\begin{center}
\includegraphics[width=0.7\textwidth]{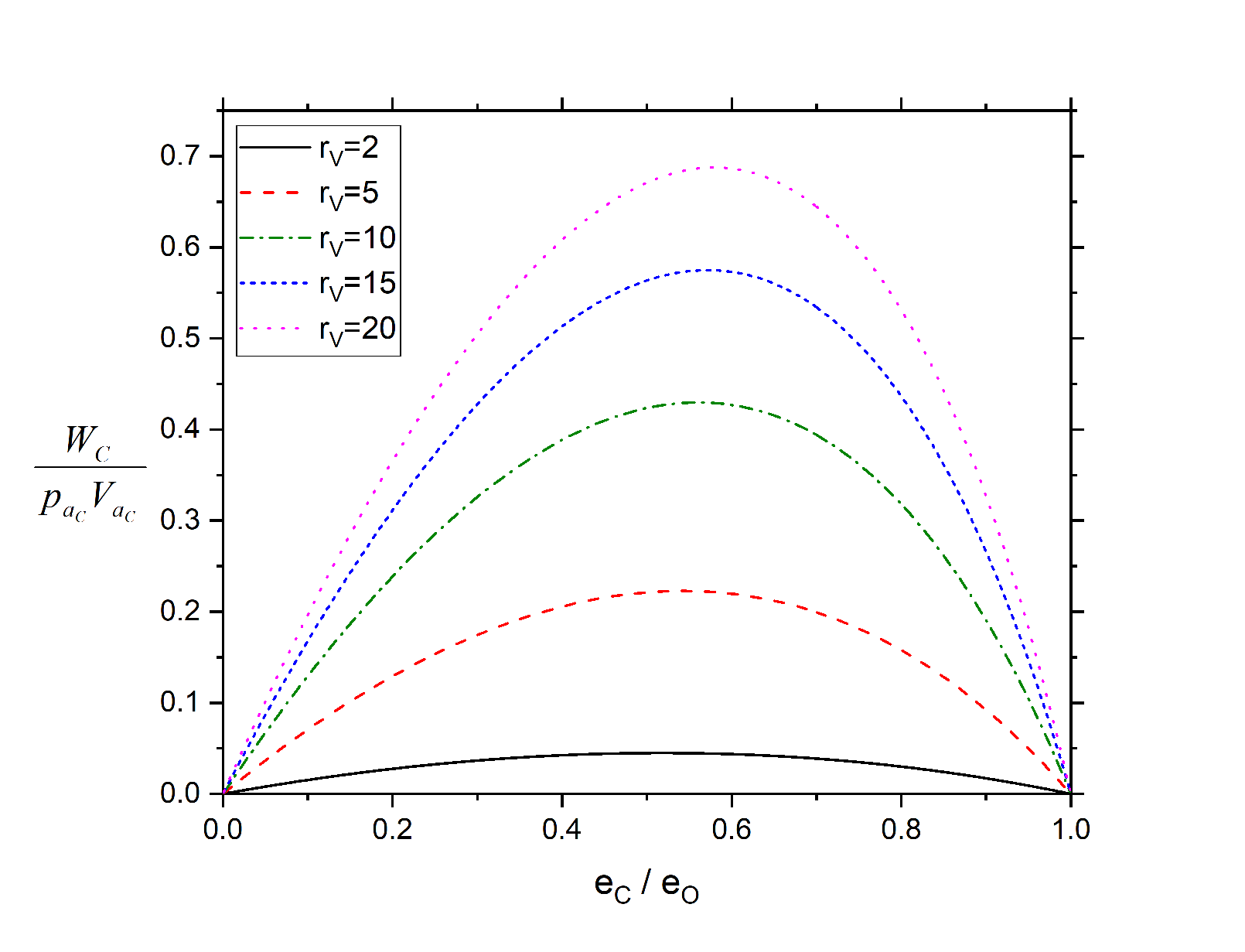}
\caption{Work per Carnot cycles $W_C$ in units of the highest energy state $p_{a_C}V_{a_C}$ varying with the efficiency for some values of $r_V$ (distinguished in the legend). The working gas $\gamma=1.4$ is the same for all cycles.}
\label{We}
\end{center}
\end{figure}

As indicated in Fig. \ref{Carnots}, the work per Carnot cycle presents a maximum for some efficiency $e_C^*$ within the range $0<e_C<e_O$. To highlight this aspect, we show in Fig. \ref{We} the work done per Carnot cycle varying with the efficiency for some values of $r_V$. The efficiency is expressed in units of the Otto cycle efficiency $e_O$ relative to each $r_V$ while the work is expressed in units of the highest energy state $p_{a_C}V_{a_C}$. It is possible to observe that $W_C$ is null for $e_C=0$ and $e_C=e_O$ and the maximum work $W_{C_{max}}$ occurs for some efficiency $e_C^*$ which depends on $r_V$.

\begin{figure}[H]
\begin{center}
\includegraphics[width=0.7\textwidth]{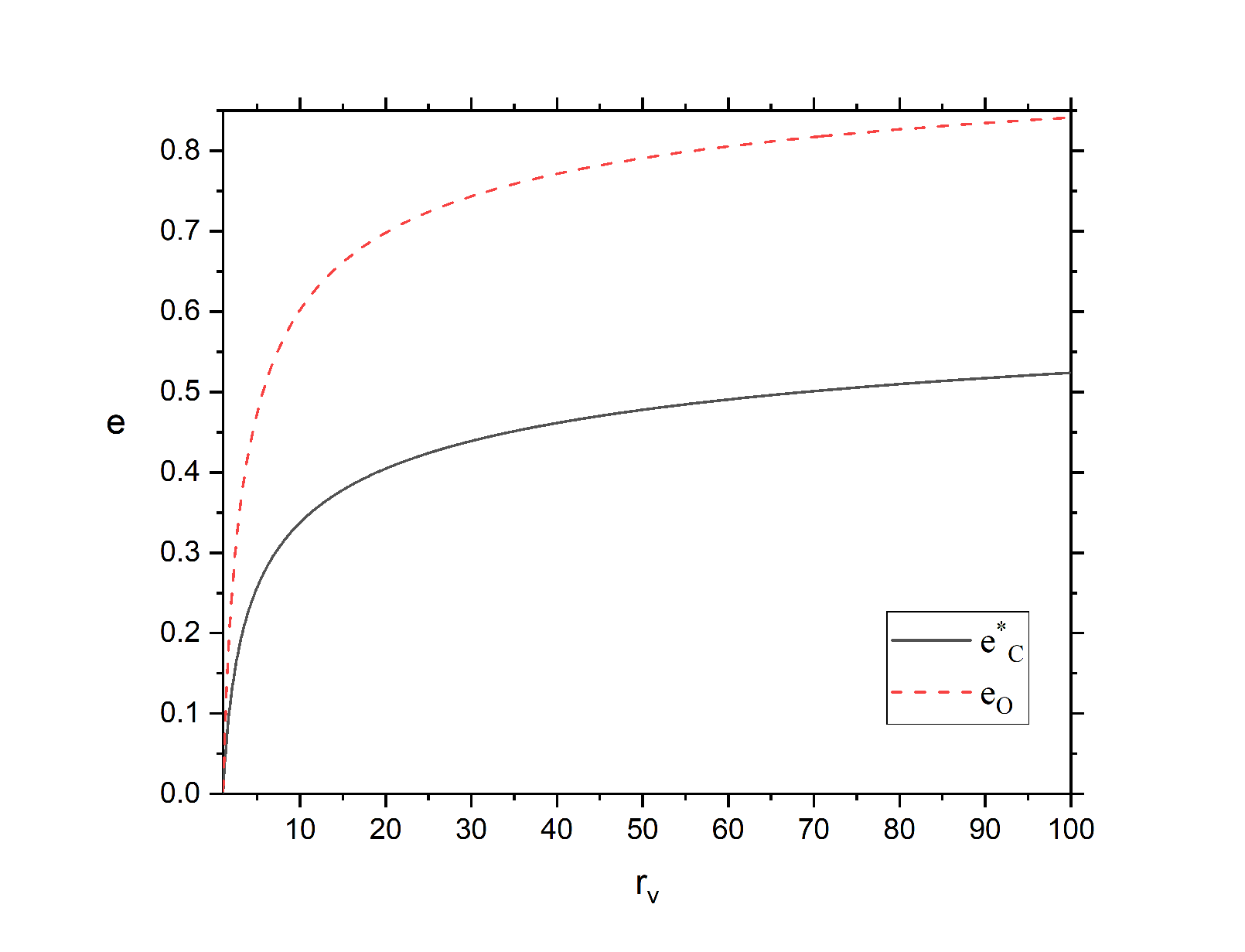}
\caption{Carnot Cycle efficiencies $e^*_C$ (solid line) that give a maximum work for $r_V$ and $\gamma=1.4$. In comparison, we depicted the Otto cycle efficiencies $e_O$ (dashed line) relative to each $r_V$.}
\label{er}
\end{center}
\end{figure}

The values for $e_C^*$ can be found by making
\begin{equation}
    \frac{\partial W_C}{\partial e_C}\Biggr|_{e_C=e_C^*}=0,
     \label{derivW1}
\end{equation}
whereby obtaining the derivative, the following expression needs to be solved
\begin{equation}
     \ln\left[(1-e_C^*)r_{V}^{\gamma-1}\right]-\frac{e_C^*}{1-e_C^*}=0.
     \label{derivW2}
\end{equation}
The above expression cannot be analytically solved for $e_C^*$. The solution has to be numerically obtained, and the dependence of $e_C^*$ on the compression ratio $r_V$ of the Carnot cycle is depicted in Fig. \ref{er}. The same graph shows the Otto efficiencies using equation (\ref{eficiO}) to verify that $e_O$ is greater than $e_C^*$ for all $r_V$ values.

\begin{figure}[H]
\begin{center}
\includegraphics[width=0.7\textwidth]{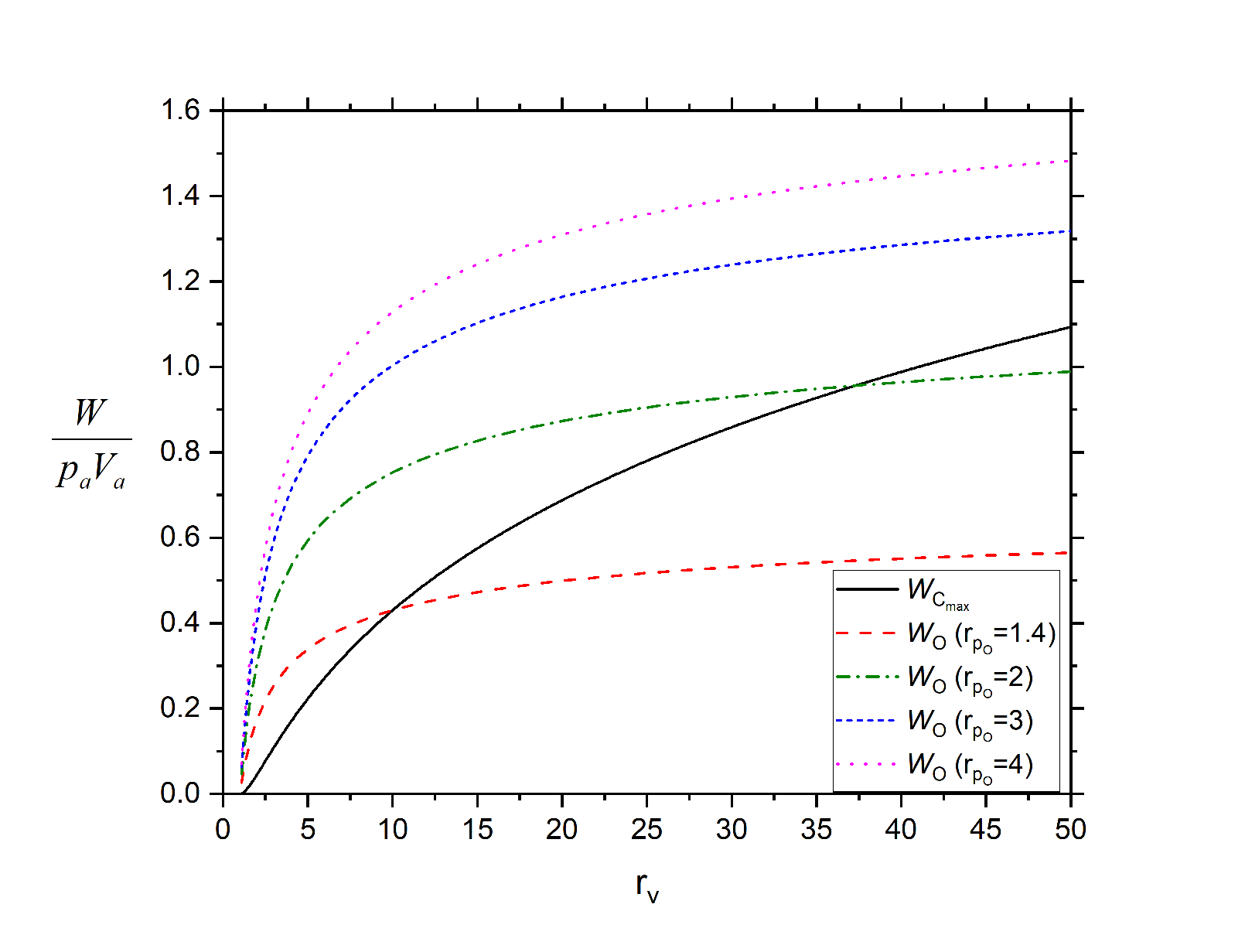}
\caption{Maximum work per Carnot cycles $W_{C_{max}}$ (solid line) for different compression ratios $r_V$. In comparison, we plot the work per Otto cycles (lines distinguished in the legend) dependence on $r_V$ for different pressure ratios $r_{p_O}$. Values of work are expressed in units of the highest energy state $p_{a_C}V_{a_C}$. The working gas $\gamma=1.4$ is the same for all cycles.}
\label{Wr}
\end{center}
\end{figure}

Substituting the values for $e_C^*$ in equation (\ref{WC2}), we find the maximum work done per Carnot cycle relative to each $r_V$ value, which is shown as the solid line of Fig. \ref{Wr}. To compare, we plot in the same graph the work done per Otto cycle with different pressure ratios $r_{p_O}$ using equation (\ref{WO2}). The work values are expressed in units of the highest energy state $p_{a_C}V_{a_C}$, which is the same for all cycles. It is possible to observe that for $r_V\leq10$ we have $W_O>W_{C_{max}}$ for all cases where $r_{p_O}>1.4$ (typical values in real spark-ignition 4-strokes internal combustion engines are $2<r_{p_O}<4$ and $r_V \sim 10$ \cite{Heywood}).

\begin{figure}[H]
\begin{center}
\includegraphics[width=0.7\textwidth]{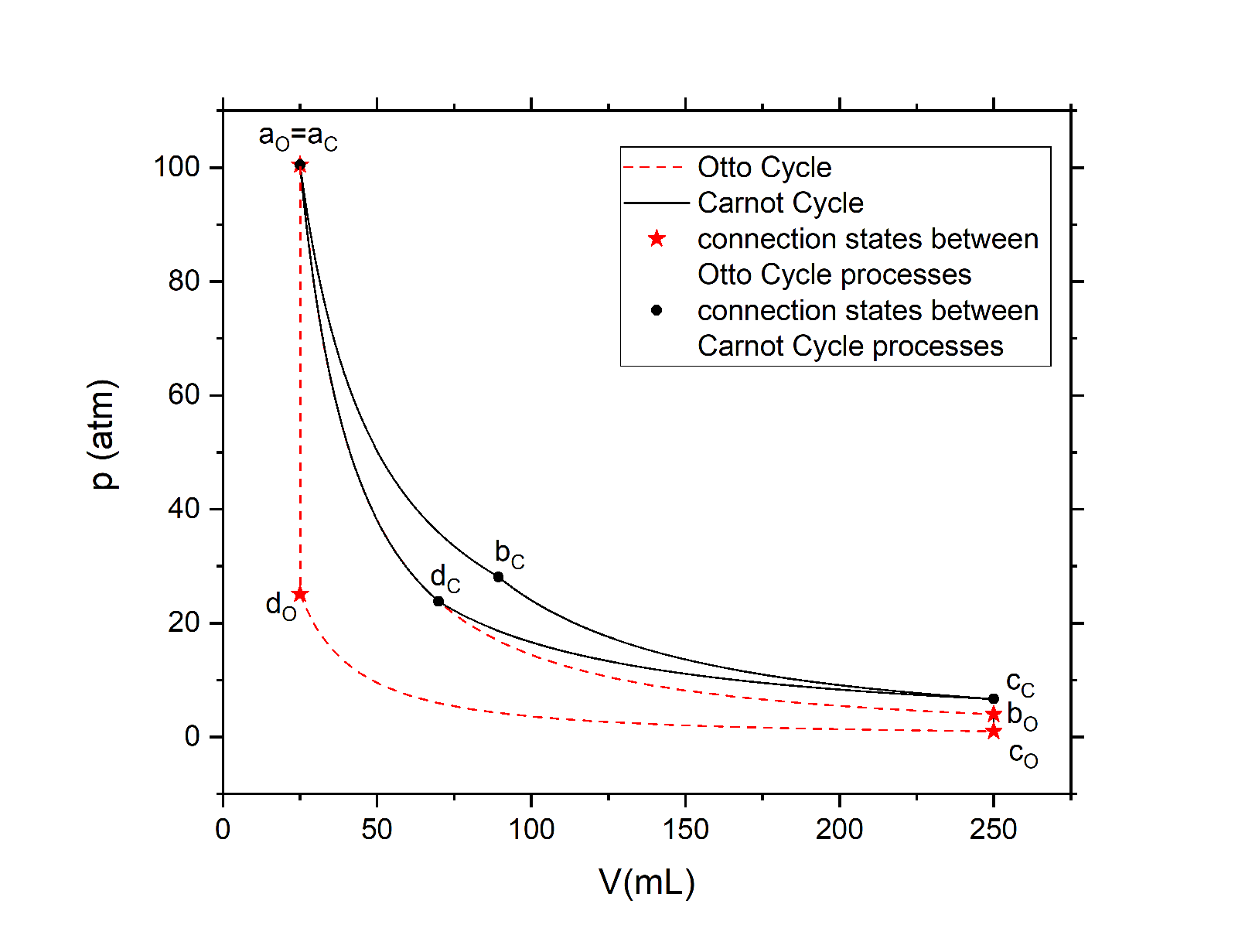}
\caption{Carnot cycle (solid line) and Otto cycle (dashed line) for the same compression ratio $r_V=10$ and working gas $\gamma=1.4$. The pressure ratio for the Otto Cycle is $r_{p_O}=3$. The Otto Cycle exhibits an efficiency of $e_O=0.602$ and a work of $W_O=191.5J$. The Carnot Cycle has an efficiency of $e^*_C=0.337$, which gives a maximum value for the work $W_{C_{max}}=82J$. For the Otto cycle, we have the connection states $(V_{b_O},p_{b_O})=(250mL, 3atm)$; $(V_{c_O},p_{c_O})=(250mL, 1atm)$ and $(V_{d_O},p_{d_O})=(25mL, 25.12atm)$. For the Carnot cycle we have the connection states $(V_{b_C},p_{b_C})=(89.64mL, 21.02atm)$; $(V_{c_C},p_{c_C})=(250mL, 5atm)$ and $(V_{d_C},p_{d_C})=(69.72mL, 17.93atm)$. The state $(V_a,p_a)=(25mL, 75.36atm)$ is chosen as being the same for both.}
\label{cycles1}
\end{center}
\end{figure}

To illustrate an example of the Carnot cycle and the Otto cycle with the same compression ratio, we depicted both with $r_V=10$ and the Otto cycle with $r_{p_O}=3$ in the $p$ vs. $V$ diagram of Fig. \ref{cycles1}. The Carnot cycle is at maximum work condition. The state $(V_a,p_a)=(25mL, 75.36atm)$ and the working gas $\gamma=1.4$ are the same for both cycles. The values of connection states are described in the figure caption. According to equation (\ref{derivW2}), by considering $r_V=10$, the maximum work value $W_{C_{max}}$ is obtained for $e_C^*=0.337$. For the Otto cycle, equation (\ref{eficiO}) gives an efficiency of $e_O=0.602$. The areas inside each cycle indicate that the work done per Otto cycle is greater than the maximum work done per Carnot cycle, which is corroborated by equations (\ref{WC2}) and (\ref{WO2}) giving $W_{C_{max}}=82J$ and $W_O=191.5J$.

\section{Carnot Cycle vs. Otto Cycle with $e_{C}=e_{O}$}
\label{sece}

We want to investigate the conditions for the Carnot cycle to exhibit an efficiency equal to that of the Otto cycle. Substituting $e_O$ given by equation (\ref{eficiO}) as $e_C$ in the equation (\ref{WC2}) and enforcing the argument inside the logarithm to be greater than one, we find the condition
\begin{equation}
    r_{V_C}>r_{V_O},
\end{equation}
i.e., the compression ratio of the Carnot cycle must be greater than that of the Otto cycle to both have the same efficiency. By equaling the right side of equations (\ref{eficiC}) and (\ref{eficiO}) we find the follow additional criteria to be obeyed
\begin{equation}
    \frac{p_{c_C}}{p_{a_C}}=\frac{1}{r_{V_C}r_{V_O}^{\gamma-1}}.
    \label{criteria}
\end{equation}

In addition, suppose the Carnot cycle is forced to perform the same work per cycle as the Otto cycle. In this case, is possible to determine an expression for $r_C$ by equaling the right sides of equations (\ref{WC2}) and (\ref{WO2}) with $e_C=e_O=1-r_{V_O}^{1-\gamma}$. This leads to the relation
\begin{equation}
    r_{V_C}=r_{V_O}\exp{\left[\frac{r_{p_O}-1}{r_{p_O}(\gamma-1)}\right]}.
    \label{rcefici}
\end{equation}

\begin{figure}[H]
\begin{center}
\includegraphics[width=0.7\textwidth]{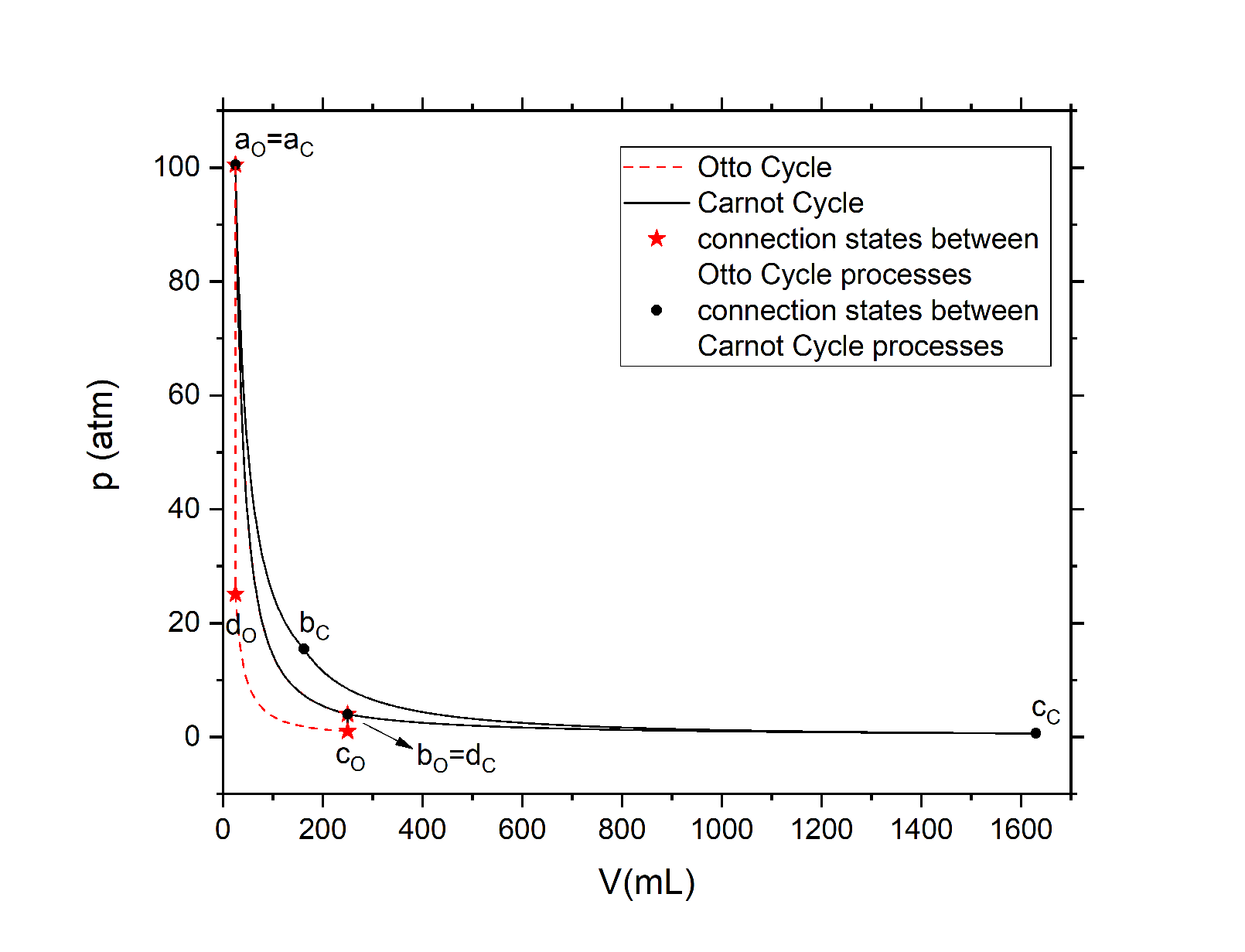}
\caption{Carnot cycle (solid line) and Otto cycle (dashed line) for the same efficiency $e_C=e_O=0.602$, work per cycle $W_C=W_O=191.5J$ and working gas $\gamma=1.4$. The parameters of the Otto Cycle are the same as used in Fig. \ref{cycles1}. The Carnot Cycle must present $r_{V_C}=52.9$ to achieve the conditions $e_C=e_O$ and $W_C=W_O$. For the Carnot cycle we have the connection states $(V_{b_C},p_{b_C})=(135.28mL, 13.93atm)$; $(V_{c_C},p_{c_C})=(1326.4mL, 0.57atm)$ and $(V_{d_C},p_{d_C})=(250mL, 3atm)$. The state $(V_a,p_a)=(25mL, 75.36atm)$ is chosen as being the same for both.}
\label{cycles2}
\end{center}
\end{figure}

To illustrate an example of the Carnot cycle and the Otto cycle with the same efficiency and work per cycle, we depicted both in the $p$ vs. $V$ diagram of Fig. \ref{cycles2}. The state $(V_a,p_a)=(25mL, 75.36atm)$ and the working gas $\gamma=1.4$ are the same for both cycles. The Otto cycle is identical to that of Fig. \ref{cycles1}, i.e., $r_{V_O}=10$, $r_{p_O}=3$ and $e_O=0.602$. Substituting these values in equation (\ref{rcefici}), we find that the Carnot Cycle must present a compression ratio as great as $r_{V_C}=52.9$ to achieve $e_C=e_O$ and $W_C=W_O$. According to equations (\ref{rcefici}) and (\ref{rVC}), the minimum energy state is $(V_{c_C},p_{c_C})=(1326.4mL, 0.57atm)$.

\section{Carnot Cycle vs. Otto Cycle with $\frac{T_{c_C}}{T_{a_C}}=\frac{T_{c_O}}{T_{a_O}}$}
\label{secT}

The most known comparative scenario is when the Carnot cycle is constrained to operate between the same extreme temperatures as any other thermodynamic cycle. In this case, as a consequence of the Second Law of Thermodynamics, the Carnot efficiency is inexorably the greatest. However, there is a price to pay in terms of the Carnot cycle compression ratio when we compare it with the Otto cycle with the same extreme temperatures.

Considering an ideal gas operated by both cycles, the relation $T_{c_C}/T_{a_C}=T_{c_O}/T_{a_O}$ leads to
\begin{equation}
    \frac{p_{c_C}V_{c_C}}{p_{a_C}V_{a_C}}=\frac{p_{c_O}V_{c_O}}{p_{a_O}V_{a_O}}.
    \label{relT}
\end{equation}
Combining the above relation with equations (\ref{Ottocd}), (\ref{rvo}) and (\ref{rpo}) and substituting in equation (\ref{eficiC}), we can obtain the Carnot efficiency in terms of the Otto cycle parameters which has the same extreme temperatures as
\begin{equation}
   e_C=1-\frac{1}{r_{p_O}r_{V_O}^{\gamma-1}}.
   \label{eficiCT}
\end{equation}
Using the parameters of the Otto cycle depicted in Fig. \ref{cycles1} ($r_{V_O}=10$, $r_{p_O}=3$ and $\gamma=1.4$), we find a Carnot efficiency of $e_C=0.867$. This efficiency is greater than the Otto efficiency of $e_O=0.602$, as expected for this scenario.

To investigate how large the volume displacement of the Carnot cycle must be to attain the temperatures satisfying $T_{c_C}/T_{a_C}=T_{c_O}/T_{a_O}$, we substitute equation (\ref{eficiCT}) on the work per cycle expressed by equation (\ref{WC2}) and impose the argument inside the logarithm to be greater than one. This leads to the following condition
\begin{equation}
    r_{V_C}>r_{V_O}r_{p_O}^{1/(\gamma-1)}.
\end{equation}
This requires $r_{V_C}>155.9$ in the case of using the parameters $r_{V_O}=10$, $r_{p_O}=3$, and $\gamma=1.4$ to the Carnot cycle operate between the same highest and lowest temperatures as the Otto cycle depicted in Fig. \ref{cycles1}.

The compression ratio $r_{V_C}=155.9$ and the efficiency $e_C=0.867$ leads to a null work per Carnot cycle according to equation (\ref{WC2}). Suppose now that the Carnot cycle is forced to perform the same work per cycle as the Otto cycle. In that case, it is possible to determine an expression for $r_{V_C}$ by equaling the right sides of equations (\ref{WC2}) and (\ref{WO2}) with $e_C$ given by equation (\ref{eficiCT}). This leads to the relation
\begin{equation}
    r_{V_C}=r_{V_O}r_{p_O}^{1/(\gamma-1)}\exp{\left[\frac{(r_{p_O}-1)(r_{V_O}^{\gamma-1}-1)}{(\gamma-1)(r_{p_O}r_{V_O}^{\gamma-1}-1)}\right]}.
    \label{rceficiT}
\end{equation}
In the case of using the parameters of the previous example ($r_{V_O}=10$, $r_{p_O}=3$, and $\gamma=1.4$), we find $r_{V_C}=495.6$ to the Carnot cycle with the efficiency $e_C=0.867$ and work per cycle $W_C=W_O=191.5J$, which gives a maximum volume of $V_{c_C}=12389.9mL$.

\section{Conclusions}
\label{conc}

It is a well-known result that the Carnot cycle has the highest efficiency compared with any other thermodynamic cycle constrained to operate between the same high- and low-temperature thermal reservoirs. However, comparing the Carnot cycle and the Otto cycle constrained to operate with the same compression ratios allows us to conclude that the Otto cycle has higher efficiency and work per cycle at this configuration. Furthermore, we observe a non-monotonic dependence between the work per Carnot cycle and its efficiency. In our tests, even in the maximum work per Carnot cycle scenario, the work per Otto cycle seems higher for most pressure and compression ratios cases.

For a Carnot cycle with a compression ratio higher than that of the Otto cycle, we obtained the conditions for both to present the same work per cycle when constrained, separately, the same values for the efficiencies and the extreme temperatures ratio of both. The conditions we found indicate a Carnot compression ratio significantly higher than that of the Otto cycle. This means a theoretical Carnot engine with a piston stroke length much larger than an internal combustion engine with the same work per cycle. In addition, considering the displacement slowness inherent to the isothermal transformations, the theoretical Carnot engine would display fewer revolutions per minute compared to an internal combustion engine, meaning lower power even when performing the same work per cycle.

%\printbibliography

\end{document}